\documentclass[aps,prl,reprint,superscriptaddress,longbibliography,
  amsmath,amssymb,floatfix]{revtex4-2}
\usepackage{graphicx}
\usepackage{bm}
\usepackage{dcolumn}
\usepackage{booktabs}
\usepackage{xcolor}
\usepackage[colorlinks=true,linkcolor=blue,citecolor=blue,urlcolor=blue]{hyperref}

\newif\ifwithsupp
\withsupptrue
\ifwithsupp
  \newcommand{\smref}[2]{\ref{#1}}
\else
  \newcommand{\smref}[2]{#2}
\fi

\usepackage{etoolbox}
\makeatletter
\def\print@author@notes\@join#1#2#3{%
  \ifstrempty{#2}{}{\print@author@notes#2\textsuperscript{,\,}}%
  \frontmatter@footnote{#3}%
}
\patchcmd{\doauthor}{\frontmatter@footnote{#2}}{\print@author@notes#2}{}{%
  \PackageError{authornotes}{Could not patch REVTeX author notes}{}%
}
\makeatother
\begin{document}
\title{Hidden side-channels in Decoy-State Quantum Key Distribution}

\author{Yu Hao Lin}
\thanks{These authors contributed equally to this work.}
\affiliation{Department of Physics, National University of Singapore, 2 Science Drive 3, Singapore 117551}

\author{Wen-Bin Luo}
\thanks{These authors contributed equally to this work.}
\email[Contact author: ]{wb.luo@nus.edu.sg}
\affiliation{Department of Physics, National University of Singapore, 2 Science Drive 3, Singapore 117551}
\affiliation{Centre for Quantum Technologies, National University of Singapore, 3 Science Drive 2, Singapore 117543}

\author{Hoi-Kwong Lo}
\email[Contact author: ]{hoikwonglo@nus.edu.sg}
\affiliation{Department of Physics, National University of Singapore, 2 Science Drive 3, Singapore 117551}
\affiliation{Centre for Quantum Technologies, National University of Singapore, 3 Science Drive 2, Singapore 117543}
\affiliation{Department of Electrical and Computer Engineering, University of Toronto, 10 King's College Road, Toronto, Ontario M5S 3G4, Canada}
\affiliation{Quantum Bridge Technologies Inc., 108 College Street, Toronto, Ontario, Canada}

\begin{abstract}
The decoy-state method is central to practical quantum key distribution with weak coherent pulses. Here, we show that external intensity modulation can introduce a hidden intra-pulse side-channel even when pulses are independent and identically distributed. Time-varying modulation imprints the intensity setting on the temporal amplitude and phase of the pulse, making signal and decoy states distinguishable at fixed photon number. This violates the indistinguishability assumption underlying standard decoy-state estimation and can substantially reduce the certified secret-key rate. Here, we quantify the photon-number-dependent distinguishability and its strong dependence on the ratio of electrical to optical pulse durations. Our results show that suppressing inter-pulse patterning alone is insufficient to ensure decoy-state security and motivate characterization of the full temporal modes of the emitted pulses.
\end{abstract}
\maketitle
\textit{Introduction.---} Quantum key distribution (QKD) enables distant users to establish secret keys with security grounded in quantum mechanics~\cite{Bennett_84,Ekert_91,Xu2020}.
Practical systems commonly replace ideal single-photon sources with readily available phase-randomized weak coherent pulses, whose multiphoton components make them vulnerable to photon-number-splitting attacks.
The decoy-state method addresses this problem by randomly varying the mean photon number of the emitted pulses.
This allows users to estimate the single-photon contribution to detections and its error rate, enabling secure key extraction over lossy channels~\cite{Hwang2003,LoMaChen2005,Wang2005,Ma2005}.
Following the first proof-of-principle experiment~\cite{Zhao2006}, long-distance fiber~\cite{Peng2007,Rosenberg2007,Yuan2007} and free-space demonstrations~\cite{Schmitt2007} established the feasibility of long-distance quantum communication with practical laser sources.
Fiber systems subsequently achieved megabit-per-second key generation at gigahertz clock rates~\cite{Dixon2008}, with secret-key rates later exceeding 100 Mb/s~\cite{Li2023}. Decoy-state QKD has also been demonstrated in integrated silicon photonics~\cite{Wei2020} and over satellite-to-ground links~\cite{Liao2017,Li2025}.
Moreover, the decoy-state method has been incorporated into measurement-device-independent (MDI) QKD ~\cite{Lo2012MDIQKD,LiuMDI2013,TangLoMDI2014}, which automatically short-circuit all detector side channels. Nonetheless, source side channels remain an active area of research.

The decoy-state method requires accurate calibration of the mean photon number for each intensity setting and indistinguishability of signal and decoy states with the same photon number in all degrees of freedom accessible to an eavesdropper~\cite{Hwang2003,LoMaChen2005,Wang2005,Ma2005}.
Intensity modulation is a key physical step in meeting these requirements.
Different decoy intensities can be generated by directly modulating the pump current of a laser diode~\cite{HuangAnqi2018,DeLaCruz2020} or by externally modulating pulses from a common laser source~\cite{Zhao2006,Lu2021,Roberts2018,Li2025}.
External schemes include widely used Mach--Zehnder interferometric (MZI) intensity modulators~\cite{Lu2021} and Sagnac interferometric modulators~\cite{Roberts2018,Li2025}.
Separating pulse generation from intensity modulation avoids the changes in emission timing and pulse shape that can arise from switching the laser pump current.
The common-path Sagnac design also improves stability, reduces the sensitivity of optical intensity to voltage deviations~\cite{Roberts2018}.

However, despite rapid improvements in experimental performance, security analyses still do not fully account for the behavior of practical devices, leaving a substantial gap between theoretical assumptions and experimental implementations~\cite{Xu2020}. During optical pulse modulation, the actual intensity of a pulse can depend on preceding intensity settings, giving rise to the pattern effect~\cite{Yoshino2018}. Previous studies have proposed ways to suppress these inter-pulse correlations~\cite{Roberts2018} and developed security analyses that account for them in secret-key-rate estimates~\cite{Zapatero2021,Sixto2022}. Tamaki et al.\ also developed a security framework for decoy-state QKD with leakage of transmitter settings~\cite{Tamaki2016}. Recent work has identified hidden multidimensional modulation as a vulnerability in quantum protocols, including polarization-encoded BB84~\cite{HiddenMod2025}. This raises the question of whether external intensity modulation can cause leakage within individual pulses even when patterning effects are suppressed. Huang et al.\ observed a pronounced side-channel when intensity modulation was implemented by gain-switching a laser diode with different pump currents, but observed no measurable timing mismatch with the external intensity modulator they tested~\cite{HuangAnqi2018}. Existing frameworks for QKD optical-component characterization and system security evaluation have yet to account for this intra-pulse effect~\cite{ETSI_GSQKD011,ISO23837_1}. In summary, no significant intra-pulse side-channel has so far been found for external modulators in decoy-state QKD.

Here, we show that, rather surprisingly, external intensity modulation can introduce a substantial hidden intra-pulse side-channel even when conventional intensity patterning is suppressed. We consider independent and identically distributed emitted pulses, with intensity settings drawn independently from a fixed distribution and pulse preparation independent of preceding settings. Our finding is general and applies to both Sagnac-loop and MZI setups. Using a Sagnac intensity modulator designed to mitigate patterning effects as a representative example~\cite{Roberts2018}, we show that signal and decoy pulses can occupy distinguishable temporal modes even when their normalized intensity profiles are nearly identical. We quantify this photon-number-dependent distinguishability and show that it depends strongly on the ratio of the electrical pulse duration to the optical pulse width. For a fixed optical pulse width, keeping the distinguishability within a given tolerance imposes a minimum duration on the electrical modulation window. Suppressing inter-pulse patterning effects alone is therefore insufficient to ensure decoy-state security, and the full temporal modes of the emitted pulses must be characterized.

\textit{Intensity modulation.---} We take the Sagnac intensity modulator of Roberts et al.~\cite{Roberts2018} as an example. Its asymmetric coupler has power reflectivity $R$ and transmissivity $T$ ($R+T=1$). The coupler splits an input envelope $\Psi(t)$ into two counterpropagating fields. We assume that both fields return simultaneously and that the drive imparts a phase shift $\phi_x(t)=\pi V_x(t)/V_\pi$ to only one field. Here $V_x(t)$ is the effective drive voltage, $V_\pi$ is the half-wave voltage, and $x\in\{\mu,\nu\}$ labels the signal and nonvacuum decoy settings. Recombination at the selected port gives the output field
\begin{equation}
 A_x(t)=\Psi(t)\tau_x(t),\qquad
 \tau_x(t)=R-Te^{i\phi_x(t)} .
 \label{eq:sagnac-transmission}
\end{equation}
The two terms in $\tau_x$ come from two reflections and two transmissions, respectively. The optical layout is given in Sec.~\smref{sec:sagnac}{S1} of the Supplemental Material~\footnote{See Supplemental Material for the Sagnac (Sec.~\smref{sec:sagnac}{S1}) and Mach--Zehnder (Sec.~\smref{sec:mzi}{S3}) intensity modulation models.}.

A decoy state is prepared without applying any drive voltage, so $\tau_\nu=R-T$. The signal drive targets the transmission maximum at $\phi_\mu=\pi$, where $\tau_\mu=1$. The drive waveform for each setting is reproducible and independent of the settings of neighboring pulses.

If the drive varies over the optical pulse, the signal transmission coefficient $\tau_\mu(t)$ varies in both magnitude and phase. The resulting signal and decoy fields can therefore differ in their temporal amplitude and phase profiles. These differences are captured by the normalized temporal modes introduced below.

\begin{figure}[t]
\includegraphics[width=0.95\columnwidth]{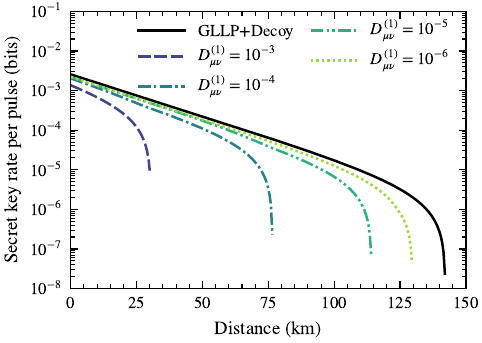}
\caption{Secret-key-rate lower bound versus fiber length at fixed single-photon trace distances $D^{(1)}_{\mu\nu}$. Colored curves: indicated $D^{(1)}_{\mu\nu}$, with the $n\geq2$ sectors following Eq.~\eqref{eq:photon-number-distance}; black: indistinguishable signal and decoy states ($D^{(1)}_{\mu\nu}=0$). A positive bound at zero fiber length requires $D^{(1)}_{\mu\nu}<D^{(1)}_{\rm crit}=4.50\times10^{-3}$. Key rates use asymptotic weak-plus-vacuum decoy-state BB84 with fixed $\mu=0.48$, $\nu=0.12$ and GYS channel parameters~\cite{GYS2004,Ma2005}; remaining parameters are listed in Table~\smref{tab:supp-gys}{SIV}. Only positive bounds are shown.}
\label{fig:keyrate-vs-D1}
\end{figure}

\textit{Hidden time-varying side-channel.---} To quantify how much information about the intensity setting this temporal variation carries, we separate the emitted pulse energy from the shape of its complex field. For settings with $\mathcal N_x>0$, we define
\begin{equation}
u_{x}(t)=\frac{A_{x}(t)}{\sqrt{\mathcal N_{x}}},\qquad
\mathcal N_{x}=\int |A_{x}(t)|^2\,dt
\label{eq:output-mode}
\end{equation}
With the same input mean photon number and fixed attenuation, the emitted mean photon numbers satisfy $\nu/\mu=\mathcal N_{\nu}/\mathcal N_{\mu}$. The normalized shape $u_{x}(t)$ is the probability amplitude of the one-photon state $|1,u_x\rangle=\int u_x(t)|t\rangle\,dt$ in the time basis. The single-photon mode overlap between the two settings is
\begin{equation}
 \gamma_{\mu\nu}=\langle1,u_\mu|1,u_\nu\rangle
 =\int u_\mu^*(t)u_\nu(t)\,dt.
 \label{eq:mode-overlap}
\end{equation}
Even if $|u_\mu(t)|^2=|u_\nu(t)|^2$, a relative phase that varies across the pulse can reduce $|\gamma_{\mu\nu}|$ below unity. More generally, $|\gamma_{\mu\nu}|=1$ if and only if the two modes differ only by a global phase.

Global phase randomization of the emitted coherent pulse removes coherence between different photon numbers while preserving the temporal mode in each sector. The emitted state at mean photon number $x$ is
\begin{equation}
 \rho_x=\sum_{n=0}^{\infty}e^{-x}\frac{x^n}{n!}\rho_{x|n},
 \qquad \rho_{x|n}=|n,u_x\rangle\langle n,u_x| ,
 \label{eq:phase-randomized-state}
\end{equation}
where $n$ is the photon number. We compare the two settings at fixed bit and basis, assuming identical states in the other optical degrees of freedom. Since all $n$ photons occupy $u_x$, the conditional-state overlap is $\langle n,u_\mu|n,u_\nu\rangle=\gamma_{\mu\nu}^{\,n}$. The pure-state trace distance is therefore
\begin{equation}
 D_{\mu\nu}^{(n)}
 =\tfrac12\|\rho_{\mu|n}-\rho_{\nu|n}\|_1
 =\sqrt{1-|\gamma_{\mu\nu}|^{2n}},\quad n\geq1 .
 \label{eq:photon-number-distance}
\end{equation}
Notice that the distinguishability is photon-number dependent. Operationally, this distance is the largest possible difference between the probabilities of a measurement outcome for the two states (see Eq.~\eqref{eq:decoy-probability-bounds} below). It thus bounds how differently signal and decoy pulses containing the same number of photons can behave under a common measurement. In the zero-photon sector, the two settings emit the same vacuum state, so $D_{\mu\nu}^{(0)}=0$. For nonvacuum pulses, the intensity setting can be encoded in the amplitude or phase of the normalized complex field.

The temporal-mode overlap in Eq.~\eqref{eq:mode-overlap} reflects both the amplitude mismatch and the time-dependent relative phase.
Each additional photon multiplies the conditional-state overlap by $\gamma_{\mu\nu}$. Thus, for $0<|\gamma_{\mu\nu}|<1$, even for a fixed single-photon mode mismatch, the magnitude of the conditional-state overlap decreases and the trace distance increases with $n$. 
It is worth noting that in the Trojan-horse attack examples of Tamaki et al.~\cite{Tamaki2016}, the back-reflected light carries the intensity
setting in a separate optical mode, whereas in our case the setting is
encoded directly in the temporal mode of the signal photons, making the
trace distance photon-number dependent (see
Sec.~\smref{sec:tcl}{S4\,A} of the Supplemental Material).
The distinguishability of the intensity settings therefore varies across photon-number sectors. In the next section, we use the photon-number-dependent trace distance $D_{\mu\nu}^{(n)}$ to discuss the estimation of the single-photon error rate and to assess the effect of the temporal side-channel on the secret-key rate.

\begin{figure}[t]
\includegraphics[width=\columnwidth]{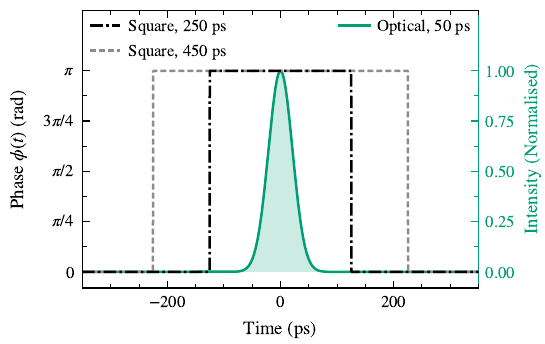}
\caption{Signal phase $\phi_\mu(t)$ for ideal rectangular drives with $W_{\rm elec}=250$~ps (black) and $450$~ps (gray); the decoy phase is zero. Green: Gaussian optical intensity, $W_{\rm opt}=50$~ps FWHM (right axis).}
\label{fig:voltage-profiles}
\end{figure}

\begin{figure}[h]
\centering
\includegraphics[width=\columnwidth]{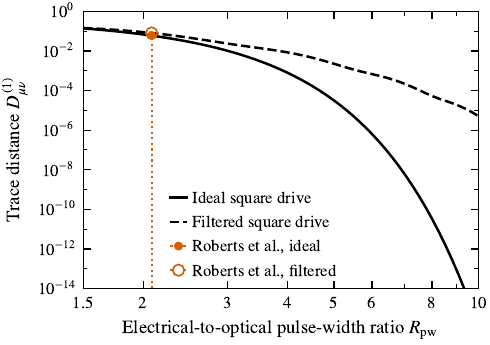}
\caption{Single-photon signal--decoy trace distance $D^{(1)}_{\mu\nu}$ of the 75:25 Sagnac intensity modulator versus the nominal electrical-to-optical pulse-width ratio $R_{\rm pw}=W_{\rm elec}/W_{\rm opt}$, for ideal (black) and bandwidth-limited (dashed) rectangular drives and a Gaussian optical pulse with $W_{\rm opt}=50$~ps intensity FWHM. Open circles: the ratio of Ref.~\cite{Roberts2018}, $R_{\rm pw}=125/60\simeq2.08$. Filter parameters are listed in Table~\smref{tab:supp-params}{SI}.}
\label{fig:pulse-ratio-sweep}
\end{figure}

\textit{Impact of the hidden side-channel in intensity modulation on the key rate.---} Decoy-state estimation assumes that signal and decoy states with the same photon number have identical detection probabilities and error rates. A temporal-mode mismatch can make these quantities depend on the intensity setting. So the estimation must account for their differences. Let $Y_n^x$ and $e_n^x$ denote the yield and bit-error rate conditional on $n$ photons at setting $x$. The trace distance in Eq.~\eqref{eq:photon-number-distance} bounds the difference in the probability of any measurement outcome \cite{Tamaki2016,HuangAnqi2018}.
Following the conservative convention of Ref.~\cite{HuangAnqi2018}, we use
\begin{equation}
 \max\!\left\{|Y_n^\mu-Y_n^\nu|,
 |Y_n^\mu e_n^\mu-Y_n^\nu e_n^\nu|\right\}
 \le 2D_{\mu\nu}^{(n)} .
 \label{eq:decoy-probability-bounds}
\end{equation}
We apply these constraints to asymptotic BB84 with one nonvacuum decoy and vacuum, assuming an infinite data size. With a basis-independent average single-photon source state and basis-independent detection efficiency, the complementary-basis single-photon bit-error estimate bounds the phase error of the key bits. The certified key rate per signal pulse is bounded from below by~\cite{Ma2005,HuangAnqi2018,Tamaki2016}
\begin{align}
 R_{\rm key}^{\rm L}=\max\bigl\{0,\;q\bigl[
 &\mu e^{-\mu} Y_1^{\mu,{\rm L}}
   \bigl(1-h_2(\min\{e_1^{\mu,{\rm U}},1/2\})\bigr)\notag\\
 &-f_{\rm EC}Q_\mu h_2(E_\mu)\bigr]\bigr\},
 \label{eq:key-rate-v7}
\end{align}
where $Q_\mu$ and $E_\mu$ are the signal gain and quantum bit-error rate in the key basis, $q$ is the sifting factor, $h_2$ is the binary entropy, and $f_{\rm EC}$ is the error-correction inefficiency. The single-photon yield lower bound $Y_1^{\mu,{\rm L}}$ and phase-error upper bound $e_1^{\mu,{\rm U}}$ are derived in Sec.~\smref{sec:keyrate}{S4} of the Supplemental Material.
As $D_{\mu\nu}^{(n)}$ varies with $n$, we retain the photon-number dependence in the Poisson-weighted corrections, summing through $n=15$ and bounding the remaining tail analytically, as detailed in Sec.~\smref{sec:truncation}{S4\,E} of the Supplemental Material.

Figure~\ref{fig:keyrate-vs-D1} shows how single-photon signal--decoy distinguishability affects the secret-key-rate lower bound when the signal and decoy intensities are held fixed. At $D^{(1)}_{\mu\nu}$ on the order of $10^{-6}$, the reduction in the bound is small over most of the transmission range, and a positive key rate can still be certified up to approximately $133$~km. As $D^{(1)}_{\mu\nu}$ increases, the resulting uncertainty in the single-photon yield and phase-error estimates becomes more consequential, particularly at longer distances where detection probabilities are lower. At $D^{(1)}_{\mu\nu}=7.9\times10^{-4}$, the maximum distance for certifying a positive key rate falls to approximately $35.4$~km. The secure key rate vanishes even at zero fiber length once $D^{(1)}_{\mu\nu}$ reaches approximately $4.5\times10^{-3}$.

\textit{Modeling optical and electrical pulses.---} We use the Sagnac model of Roberts et al.~\cite{Roberts2018}, detailed in Sec.~\smref{sec:sagnac}{S1} of the Supplemental Material. We choose the nominal signal mean photon number $\mu=0.48$, following Ref.~\cite{Ma2005}. For a 75:25 coupler, the ideal bright- and dark-fringe transmissions in Eq.~\eqref{eq:sagnac-transmission} give a nominal decoy mean photon number of $\nu=0.12$. We model the optical pulse as a Gaussian pulse with a full width at half maximum (FWHM) of $W_{\rm opt}=50$~ps.  For the electrical pulse, we first consider the idealized case of a rectangular pulse. Practical pulse shapes arising from bandwidth limitations are discussed later. If the electrical pulse is modeled as a Gaussian (see Sec.~\smref{sec:gaussian}{S2} of Supplemental Material), the side-channel effect is much stronger. The same problem arises in a balanced push--pull MZI intensity modulator, where finite-bandwidth distortion produces different normalized signal and decoy amplitude profiles even though the average optical phase is constant (Sec.~\smref{sec:mzi}{S3} of the Supplemental Material). Under the bandwidth-limited drives discussed below, the MZI and Sagnac single-photon trace distances largely overlap, and both key-rate lower bounds vanish at nearly the same electrical pulse width.

Figure~\ref{fig:voltage-profiles} shows two ideal rectangular phase profiles with peak $\pi$, which are aligned to the same input optical pulse and have different durations. We define $R_{\rm pw}=W_{\rm elec}/W_{\rm opt}$, with $W_{\rm elec}$ the duration of the rectangular phase window or the Gaussian phase FWHM. The decoy drive is zero in both cases. Even if the phase shift is constant within a finite rectangular window, the part of the optical pulse outside that window experiences a different attenuation from that at the center of the signal pulse. The normalized signal envelope can therefore differ from the decoy envelope.

\begin{figure}[t]
\centering
\includegraphics[width=\columnwidth]{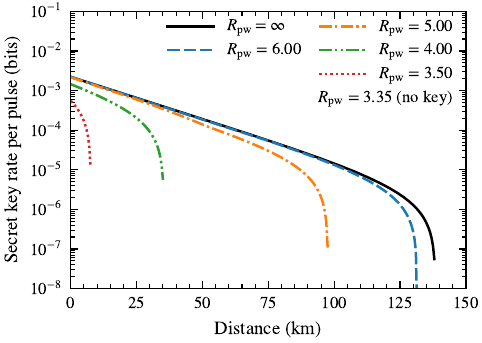}
\caption{Secret-key-rate lower bound versus fiber length for \textit{ideal} rectangular drives of the 75:25 Sagnac intensity modulator at the indicated electrical-to-optical pulse-width ratios $R_{\rm pw}$, with a Gaussian optical pulse of $W_{\rm opt}=50$~ps intensity FWHM. Dotted: infinitely wide electrical pulse ($D^{(1)}_{\mu\nu}=0$). No positive key-rate lower bound is obtained at the critical ratio $R_{\rm pw}^{\rm crit}=3.35$. Key rates use asymptotic weak-plus-vacuum decoy-state BB84 with fixed $\mu=0.48$, $\nu=0.12$ and GYS channel parameters~\cite{GYS2004,Ma2005}. Only positive bounds are shown; exact values are in Table~\ref{tab:ideal}.}
\label{fig:key-rate-vs-length}
\end{figure}

Figure~\ref{fig:pulse-ratio-sweep} shows the single-photon trace distance
$D^{(1)}_{\mu\nu}$ versus the electrical-to-optical pulse-width ratio
$R_{\mathrm{pw}}$ for ideal rectangular (black) and bandwidth-limited
(dashed) drives. We discuss the latter in the next section. For both
drives, $D^{(1)}_{\mu\nu}$ decreases as the modulation window widens,
raising the secret-key-rate lower bound (Fig.~\ref{fig:key-rate-vs-length}).
For the ideal drive, the threshold $D^{(1)}_{\mu\nu}=4.5\times10^{-3}$ corresponds to
$R_{\mathrm{pw,crit}}\simeq3.35$ (Table~\ref{tab:ideal}).
At $R_{\mathrm{pw}}=6.00$, the trace distance drops to $6.3\times10^{-7}$,
and a positive key rate can be certified up to $131.5$~km, close to the $138.5$~km limit for an infinitely wide window.
This improvement follows from the rapid decay of the Gaussian optical intensity in the tails. Widening the window moves its edges deeper into the Gaussian tails, sharply reducing the optical weight outside the window and hence the distinguishability.

The simulations show that even with ideal rectangular modulation, the portion of the optical pulse outside the modulation window can make the signal and decoy states distinguishable. Widening the window mitigates this temporal-mode mismatch. 
For the operating conditions reported by Roberts et al.~\cite{Roberts2018}, the electrical-to-optical pulse-width ratio is $R_{\mathrm{pw}}\simeq 2.08$, as indicated in
Fig.~\ref{fig:pulse-ratio-sweep}. 
At this ratio, the ideal rectangular-drive model gives $D^{(1)}_{\mu\nu}=5.94\times10^{-2}$, and the resulting secret-key-rate lower bound is zero.
Thus, even when inter-pulse patterning effects are suppressed, the security analysis must account for the possibility that signal and decoy states with the same photon number remain distinguishable.

\begin{table}
\caption{Secret-key-rate lower bounds $R(50\,\mathrm{km})$ at a fiber length of $50$~km, maximum positive key-rate distance $L_{\text{max}}$ and single-photon trace distances $D^{(1)}_{\mu\nu}$ for ideal rectangular modulation of a Gaussian optical pulse with a $50$-ps intensity FWHM. The mean photon numbers are fixed at $\mu = 0.48$ and $\nu = 0.12$~\cite{Ma2005,Roberts2018}. The final row gives the approximate pulse-width threshold at which the key-rate bound vanishes.}
\label{tab:ideal}
\begin{ruledtabular}
\begin{tabular}{cccc}
$R_{\mathrm{pw}}$ & $D^{(1)}_{\mu\nu}$ & $R(50\,\mathrm{km})$ (bit/pulse) & $L_{\max}$ (km) \\
\hline
$\infty$ & 0 & $1.91\times10^{-4}$ & 138.5 \\
6.00 & $6.3\times10^{-7}$ & $1.90\times10^{-4}$ & 131.5 \\
5.00 & $3.1\times10^{-5}$ & $1.38\times10^{-4}$ & 97.7 \\
4.00 & $7.9\times10^{-4}$ & 0 & 35.4 \\
3.50 & $3.1\times10^{-3}$ & 0 & 7.7 \\
3.35 (cutoff) & $4.5\times10^{-3}$ & 0 & 0 \\
\end{tabular}
\end{ruledtabular}
\end{table}

\textit{Bandwidth limitation.---} Thus far, we have restricted our analysis to electrical pulses with an ideal rectangular waveform. In realistic scenarios, however, bandwidth limitations cause the electrical pulse shape to depart from the ideal rectangular form. We study this case below.

We use the response model of Gnanapandithan et al.~\cite{HiddenMod2025}, representing the arbitrary waveform generator (AWG), radio-frequency amplifier (RF Amp), and electro-optic modulator (EOM) by cascaded second-order Butterworth filters with $-3$~dB bandwidths of 25, 11, and 15~GHz, respectively  (Table~\smref{tab:supp-params}{SI} of the Supplemental Material). The decoy drive is zero. We use the nominal electrical width before filtering to define $R_{\rm pw}$ and compare directly with the ideal rectangular drives.

\begin{figure}[h]
\centering
\includegraphics[width=\columnwidth]{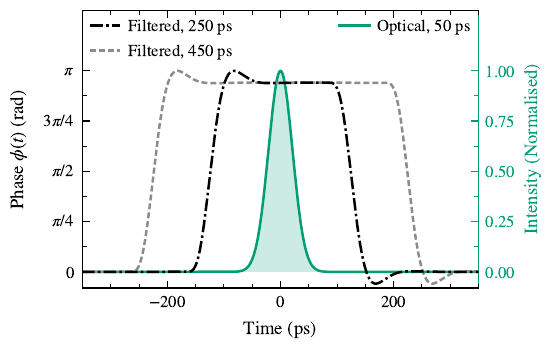}
\caption{Bandwidth-limited signal phase profiles for nominal rectangular drive widths of $250$~ps (black) and $450$~ps (gray). The AWG, RF Amp, and EOM are represented by second-order Butterworth filters with $-3$-dB bandwidths of $25$, $11$ and $15$~GHz, respectively~\cite{HiddenMod2025}. Each phase profile is aligned to the optical pulse by matching their midpoints. The green curve shows the Gaussian input optical intensity with a $50$-ps FWHM (right axis; peak-normalized).}
\label{fig:voltage-profiles-bandwidth}
\end{figure}

For an ideal rectangular drive, the temporal-mode mismatch arises from the optical tails outside the modulation window. Finite modulation bandwidth adds a contribution within the window. As shown in Fig.~\ref{fig:voltage-profiles-bandwidth}, the modulation chain introduces finite rise and fall times and ringing. Through Eq.~\eqref{eq:sagnac-transmission}, the resulting variation in the applied phase changes both the amplitude and phase of the signal field relative to the unmodulated decoy.
Figure~\ref{fig:pulse-ratio-sweep} shows that the single-photon
trace distance $D^{(1)}_{\mu\nu}$ decreases more slowly with increasing electrical-to-optical pulse-width ratio when the drive is bandwidth limited.
At the pulse-width ratio reported by Roberts et al.~\cite{Roberts2018}, the model gives $D^{(1)}_{\mu\nu}=8.05\times10^{-2}$ for the bandwidth-limited drive while $5.94\times10^{-2}$ for the ideal rectangular drive.

\begin{figure}[t]
\centering
\includegraphics[width=\columnwidth]{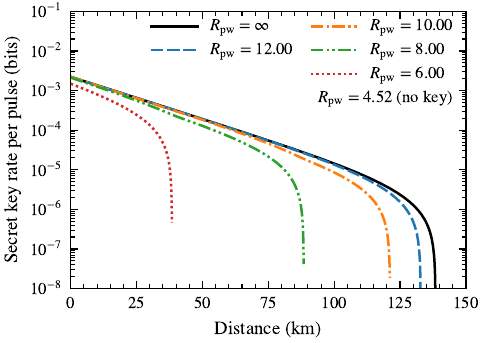}
\caption{Secret-key-rate lower bounds versus fiber length for \textit{bandwidth-limited} rectangular drives at the indicated nominal pulse-width ratios. No positive key-rate lower bound is obtained at the critical ratio $R_{\rm pw}^{\rm crit}=4.52$. All curves use a $50$-ps Gaussian optical intensity FWHM and fixed mean photon numbers $\mu=0.48$ and $\nu=0.12$~\cite{Ma2005}. Only positive bounds are shown.}
\label{fig:bandwidth-key-rates}
\end{figure}

Figure~\ref{fig:bandwidth-key-rates} shows the impact on the secret-key-rate. At the single-photon trace-distance threshold of approximately $4.5\times10^{-3}$, finite bandwidth raises the critical pulse-width ratio from $3.35$ to $4.52$ (Tables~\ref{tab:ideal} and~\ref{tab:bandwidth}).
At $R_{\mathrm{pw}}=6$, the ideal rectangular drive yields a positive
key-rate lower bound up to $131.5$~km, close to the $138.5$~km limit
for an infinitely wide modulation window. At the same ratio, however,
finite bandwidth reduces the maximum distance to $38.4$~km.
Doubling the pulse-width ratio to $R_{\mathrm{pw}}=12$ recovers much
of the lost range, bringing the maximum distance to $132.8$~km.
Therefore, for practical modulation, the electrical modulation window should be chosen using the measured or simulated modulation response so that the secret-key-rate lower bound meets the target rate at the
expected channel loss.

\begin{table}
\caption{Secret-key-rate lower bounds $R(50\,\mathrm{km})$ at a fiber length of $50$~km, maximum positive key-rate distance $L_{\text{max}}$ and single-photon trace distances $D^{(1)}_{\mu\nu}$ for bandwidth-limited rectangular drives. Remaining parameters as in Table~\ref{tab:ideal}. The AWG, RF amplifier and EOM are modeled as cascaded second-order Butterworth low-pass filters with $-3$-dB bandwidths of $25$, $11$ and $15$~GHz, respectively~\cite{HiddenMod2025}. The final row gives the approximate pulse-width threshold at which the key-rate bound vanishes. A zero entry means no positive key rate at $50$~km.}
\label{tab:bandwidth}
\begin{ruledtabular}
\begin{tabular}{cccc}
$R_{\mathrm{pw}}$ & $D^{(1)}_{\mu\nu}$ & $R(50\,\mathrm{km})$ (bit/pulse) & $L_{\max}$ (km) \\
\hline
$\infty$ & 0 & $1.91\times10^{-4}$ & 138.5 \\
12.00 & $4.9\times10^{-7}$ & $1.90\times10^{-4}$ & 132.8 \\
10.00 & $5.1\times10^{-6}$ & $1.82\times10^{-4}$ & 121.2 \\
8.00 & $5.3\times10^{-5}$ & $1.28\times10^{-4}$ & 88.4 \\
6.00 & $6.8\times10^{-4}$ & 0 & 38.4 \\
4.52 (cutoff) & $4.5\times10^{-3}$ & 0 & 0 \\
\end{tabular}
\end{ruledtabular}
\end{table}


\textit{Discussion and Conclusion.---} We identify an intra-pulse temporal side-channel introduced by external intensity modulation in decoy-state quantum key distribution. Even when the emitted pulses are independent and identically distributed, signal and decoy states conditioned on the same photon number can occupy distinguishable temporal modes, violating the equivalence assumed in standard decoy-state parameter estimation. A time-dependent relative phase can reveal the intensity setting even when the normalized intensity profiles nearly coincide. We derive photon-number-resolved trace distances from the temporal-mode overlap and use them to bound differences in yields and error yields across intensity settings, thereby incorporating the source-mode mismatch into the secret-key-rate lower bound.

Our simulations based on a Sagnac intensity modulator show that the secret-key-rate lower bound is sensitive to the duration of the electrical modulation window, even for an ideal rectangular drive. For example, a twofold increase in the electrical pulse duration (e.g., from 3 to 6 times the optical FWHM) makes the difference between a zero key rate and one close to the ideal case of indistinguishable signal and decoy states. We attribute this sensitivity to the rapid decay of the Gaussian optical pulse tails. At the same nominal electrical-to-optical pulse-width ratio, finite-bandwidth distortion further reduces the distance over which a positive key rate can be certified.

As high-speed QKD has attracted immense interest in the community~\cite{Dixon2008,Boaron2018,Wei2020,Li2023}, it is important to consider security fully from the very beginning of the design phase of a high-speed QKD system, rather than as an afterthought. In our view, security and performance go hand in hand if theorists and experimentalists work together from the very beginning of the design phase. In particular, the required secret-key rate at the target channel loss should guide the joint choice of optical pulse width and electrical modulation window in high-speed decoy-state systems. Source characterization should include the intra-pulse amplitude and phase of both signal and decoy pulses under the intended operating conditions.

We hope that our work will guide future certification and standardization efforts for QKD. Our results show that it is very important to quantify the shape and duration of the electrical driving pulse in relation to the optical FWHM pulse width. In the bigger context, the issue of source side-channels in QKD is fertile ground for research and deserves more attention in the QKD community.

\bigskip
\textit{Acknowledgments.}---This project is supported by the National Research Foundation, Singapore through the National Quantum Office, hosted in A*STAR, under its Centre for Quantum Technologies Funding Initiative (S24Q2d0009), and NUS Start-Up Grant A-0010223-00-00. Hoi-Kwong Lo acknowledges funding support from NSERC Discovery Grant, CFI, and ORF.

\bibliography{references}

\ifwithsupp
%

\clearpage
\onecolumngrid
\begin{center}
  {\large\bfseries Supplemental Material}
\end{center}

\setcounter{section}{0}
\setcounter{equation}{0}
\setcounter{figure}{0}
\setcounter{table}{0}
\renewcommand{\thesection}{S\arabic{section}}
\renewcommand{\theequation}{S\arabic{equation}}
\renewcommand{\thefigure}{S\arabic{figure}}
\renewcommand{\thetable}{S\Roman{table}}
\renewcommand{\theHsection}{S\arabic{section}}
\renewcommand{\theHequation}{S\arabic{equation}}
\renewcommand{\theHfigure}{S\arabic{figure}}
\renewcommand{\theHtable}{S\Roman{table}}
\setcounter{secnumdepth}{2}

\setlength{\parindent}{0pt}
\setlength{\parskip}{0.4\baselineskip}

\section{Sagnac Intensity Modulation}
\label{sec:sagnac}

\subsection{Sagnac intensity modulation model}

\begin{figure}[htbp]
\centering
\includegraphics[width=0.65\linewidth]{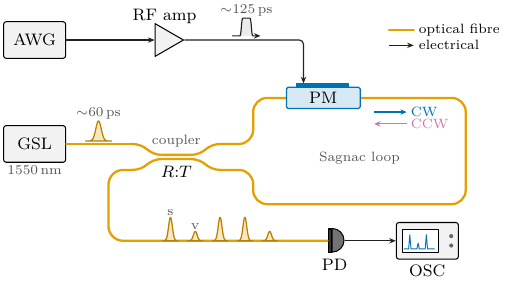}
\caption{Sagnac-loop intensity modulator. A coupler with power-splitting ratio $R:T$ splits and recombines the counterpropagating optical fields. An arbitrary waveform generator (AWG) drives the phase modulator (PM) through a radio-frequency (RF) amplifier. GSL: gain-switched laser; PD: photodetector; OSC: oscilloscope. The indicated optical and electrical pulse widths follow Ref.~\cite{Roberts2018}. All parameters are listed in Table~\ref{tab:supp-params}.}
\label{fig:sagnac-setup}
\end{figure}

We consider the Sagnac intensity modulator of Ref.~\cite{Roberts2018}, designed for patterning-free intensity modulation and illustrated in Fig.~\ref{fig:sagnac-setup}.  The coupler splits each input optical pulse into two counterpropagating fields, which travel around the loop and recombine at the same coupler. An electrical drive applied to the phase modulator controls their relative phase and hence the output intensity. We model the device at the field-amplitude level. The lossless coupler is represented by
\begin{align}
\mathcal{C}(\theta_{m})= \begin{pmatrix}
\cos \theta_{m} & -\sin \theta_{m} \\
\sin \theta_{m}  & \cos \theta_{m}
\end{pmatrix}, \qquad
\mathcal{C}^{-1}(\theta_{m}) = \begin{pmatrix}
\cos \theta_{m} & \sin \theta_{m} \\
-\sin \theta_{m}  & \cos \theta_{m}
\end{pmatrix}
\label{eq:supp-coupler-matrix}
\end{align}
where $\theta_m\in[0,\pi/2]$ is the fixed splitting angle. The power reflectivity $R$ and transmissivity $T$ of the coupler are defined as
\begin{equation}
R=\cos^2\theta_m, \ T=\sin^2\theta_m,
\qquad
R+T=1.
\label{eq:supp-coupler-ratio}
\end{equation}
The loop connects the two coupler ports, so a field leaving through one loop port returns through the other. Let $\Psi(t)$ denote the complex temporal envelope entering the first input port. Assuming that the pulse enters through the first input port, the input field vector is
\begin{align}
\left| \Psi_{\text{in}} \right\rangle =\begin{pmatrix} 1 \\ 0
\end{pmatrix} \Psi(t)=\begin{pmatrix} \Psi(t) \\ 0
\end{pmatrix}
\end{align}
The phase modulator shifts only the field transmitted at the first pass through the coupler. After one round trip, the returning fields pass through the coupler in reverse, giving
\begin{equation}
\left| \Psi_{\text{out}} \right\rangle
=\mathcal{C}^{-1}(\theta_m)\begin{pmatrix} 0 & e^{i\phi_x(t)} \\ 1 & 0 \end{pmatrix}\mathcal{C}(\theta_m)\left| \Psi_{\text{in}} \right\rangle
=\Psi(t)\begin{pmatrix} \sqrt{RT}\left[1+e^{i\phi_x(t)}\right] \\ R-Te^{i\phi_x(t)} \end{pmatrix}.
\end{equation}
Only the second output port is transmitted into the quantum channel. Using $R=\cos^2\theta_m$ and $T=\sin^2\theta_m$, the corresponding scalar envelope is
\begin{equation}
A_x(t)\equiv\Psi_{x,\mathrm{out}}(t)
=
\Psi(t)\left[R-Te^{i\phi_x(t)}\right]
=
\Psi(t)\tau_x(t),
\qquad
\tau_x(t)\equiv R-Te^{i\phi_x(t)}.
\label{eq:supp-sagnac-amplitude}
\end{equation}
Here, $\tau_x(t)$ is the complex transmission amplitude of the selected output port. The corresponding intensity at the selected output is
\begin{equation}
I_x(t)=|A_x(t)|^2 = |\Psi(t)|^2 \left[ R^2+T^2-2RT\cos\phi_x(t) \right].
\label{eq:supp-sagnac-intensity}
\end{equation}
The decoy state is prepared without an electrical drive, $\phi_\nu(t)=0$, giving $A_\nu(t)=(R-T)\Psi(t)$. The signal state is prepared by applying a phase shift of $\pi$ at the bright operating point. In the ideal limit in which this phase shift is uniform across the entire optical pulse, $A_\mu(t)=\Psi(t)(R+T)=\Psi(t)$. For a time-dependent phase profile, however, the signal envelope is represented as $A_\mu(t)=\Psi(t)[R-Te^{i\phi_\mu(t)}]$.

The normalized temporal mode defined in Eq.~\eqref{eq:output-mode} of the main text is
\begin{equation}
u_x(t)=\frac{A_x(t)}{\sqrt{\mathcal N_x}}=\frac{\Psi(t)\tau_x(t)}{\sqrt{\int |\Psi(t')|^2|\tau_x(t')|^2\,dt'}}, \qquad x\in\{\mu,\nu\}.
\end{equation}
The overlap between the signal and decoy single-photon states, Eq.~\eqref{eq:mode-overlap} of the main text, is therefore
\begin{equation}
\gamma_{\mu\nu}=\frac{\int |\Psi(t)|^2\tau_\mu^*(t)\tau_\nu(t)\,dt}{\sqrt{\int |\Psi(t)|^2|\tau_\mu(t)|^2\,dt\int |\Psi(t)|^2|\tau_\nu(t)|^2\,dt}}.
\label{eq:supp-single-photon-overlap}
\end{equation}

\begin{table}[h]
\caption{Benchmark parameters for the numerical simulations. Optical and electrical pulse widths and Sagnac coupler ratios are those reported in Ref.~\cite{Roberts2018}; the simulations use a $50$-ps optical FWHM. The bandwidth parameters and Butterworth filter model are adopted from Ref.~\cite{HiddenMod2025}.}
\label{tab:supp-params}
\centering
\begin{minipage}{0.70\columnwidth}
\begin{ruledtabular}
\begin{tabular}{l c l c}
Parameter & \multicolumn{1}{c}{Value} & Description & Reference \\
\hline
$W_{\mathrm{opt}}$ (ps) & 60 & Optical FWHM & \cite{Roberts2018} \\
$W_{\mathrm{elec}}$ (ps) & 125 & Electrical pulse width & \cite{Roberts2018} \\
$R_{\text{pw}}$ & 2.08 & $R_{\mathrm{pw}}=W_{\mathrm{elec}}/W_{\mathrm{opt}}$ & This work \\
$R$ & 0.75 & Sagnac (75:25) & \cite{Roberts2018} \\
$B_{\mathrm{AWG}}$ (GHz) & 25 & AWG bandwidth & \cite{HiddenMod2025} \\
$B_{\mathrm{RF}}$ (GHz) & 11 & RF amplifier & \cite{HiddenMod2025} \\
$B_{\mathrm{PM}}$ (GHz) & 15 & Modulator bandwidth & \cite{HiddenMod2025} \\
$m$ & 2 & Butterworth order & \cite{HiddenMod2025} \\
$\Delta t$ (ps) & 0.5 & Simulation time step & This work \\
\end{tabular}
\end{ruledtabular}
\end{minipage}
\end{table}

\subsection{Photon-number-conditioned states}

To extend this result to multiphoton emissions, we assume that, for each nonzero intensity setting $\omega\in\{\mu,\nu,\nu_1\}$, all photons occupy the same deterministic temporal mode $u_\omega(t)$. Define
\begin{equation}
a^{\dagger}(u_{\omega})=\int u_{\omega}(t)a^{\dagger}(t)\,dt, \qquad \left|n,u_{\omega}\right\rangle=\frac{[a^{\dagger}(u_{\omega})]^n}{\sqrt{n!}}\left|0\right\rangle,
\end{equation}
where $[a(t),a^{\dagger}(t')]=\delta(t-t')$. Before phase randomization, the coherent state with mean photon number $\omega$ and global optical phase $\varphi$ is
\begin{equation}
\left|\sqrt{\omega}e^{i\varphi};u_{\omega}\right\rangle=e^{-\omega/2}\sum_{n=0}^{\infty}\frac{(\sqrt{\omega}e^{i\varphi})^n}{\sqrt{n!}}\left|n,u_{\omega}\right\rangle.
\end{equation}
Alice chooses $\varphi$ uniformly and independently for each pulse. Averaging over this phase gives
\begin{align}
\rho_{\omega} & = \frac{1}{2\pi}\int_{0}^{2\pi}\left|\sqrt{\omega}e^{i\varphi};u_{\omega}\right\rangle\left\langle\sqrt{\omega}e^{i\varphi};u_{\omega}\right|\,d\varphi \notag \\
& = e^{-\omega}\sum_{n,m=0}^{\infty}\frac{\omega^{(n+m)/2}}{\sqrt{n!m!}}\left[\frac{1}{2\pi}\int_{0}^{2\pi}e^{i(n-m)\varphi}\,d\varphi\right]\left|n,u_{\omega}\right\rangle\left\langle m,u_{\omega}\right| \notag \\
& = \sum_{n=0}^{\infty}e^{-\omega}\frac{\omega^n}{n!}\left|n,u_{\omega}\right\rangle\left\langle n,u_{\omega}\right|.
\end{align}
The phase integral equals $\delta_{nm}$, removing coherence between different photon numbers while preserving the temporal-mode state within each photon-number sector. Thus,
\begin{equation}
\rho_{\omega}=\sum_{n=0}^{\infty}P_n^{\omega}\rho_{\omega|n}, \qquad P_n^{\omega}=e^{-\omega}\frac{\omega^n}{n!}, \qquad \rho_{\omega|n}=\left|n,u_{\omega}\right\rangle\left\langle n,u_{\omega}\right|.
\end{equation}
Since all $n$ photons occupy the same pure temporal mode, the overlap between the conditional $n$-photon states factorizes into $n$ identical single-photon overlaps. It follows that
\begin{align}
|\langle n,u_{\mu}|n,u_{\nu}\rangle|= |\gamma _{\mu \nu}|^{n}.
\end{align}

Eve may learn the total photon number without removing this temporal-mode information. To see this, choose an orthonormal mode basis spanning the temporal modes of the nonzero intensity settings. At most three basis modes are required, and the corresponding creation operators satisfy $[a_j,a_k^{\dagger}]=\delta_{jk}$. The total-photon-number operator on this mode subspace is
\begin{equation}
N_{\mathrm{total}}=a_1^{\dagger}a_1+a_2^{\dagger}a_2+a_3^{\dagger}a_3,
\end{equation}
with unused basis modes taken to be in vacuum. Since each $a^{\dagger}(u_\omega)$ is a linear combination of the basis-mode creation operators,
\begin{equation}
[N_{\mathrm{total}},a^{\dagger}(u_\omega)]=a^{\dagger}(u_\omega), \qquad [N_{\mathrm{total}},[a^{\dagger}(u_\omega)]^n]=n[a^{\dagger}(u_\omega)]^n.
\end{equation}
Using $N_{\mathrm{total}}|0\rangle=0$, it follows that
\begin{align}
N_{\mathrm{total}}\left|n,u_\omega\right\rangle & = \frac{1}{\sqrt{n!}}N_{\mathrm{total}}[a^{\dagger}(u_\omega)]^n\left|0\right\rangle \notag \\
& = \frac{1}{\sqrt{n!}}[N_{\mathrm{total}},[a^{\dagger}(u_\omega)]^n]\left|0\right\rangle \notag \\
& = n\left|n,u_\omega\right\rangle.
\end{align}
The states associated with different intensity settings therefore belong to the same total-photon-number eigenspace when they contain the same $n$, even though their temporal modes may differ.

An ideal quantum nondemolition measurement that resolves only $N_{\mathrm{total}}$, without resolving the individual mode occupations, leaves each conditional state $\rho_{\omega|n}$ unchanged. Since phase randomization has already produced a mixture of definite photon-number states, Eve can obtain $n$ and retain the setting-dependent temporal-mode state within that sector. The zero-photon component is the same vacuum state for every setting; when $\nu_1=0$, the vacuum decoy emits only this component.

\subsection{Sagnac intensity modulation with a Gaussian drive}
\label{sec:gaussian}
In the main text, the signal phase follows either an ideal rectangular electrical pulse or a bandwidth-filtered one. In both cases, the phase is close to constant near the center of the optical pulse, and the signal and decoy modes differ mainly in the tails of the optical pulse. Here we consider the opposite: an ideal Gaussian drive. Its phase has no flat region, so it varies across the whole optical pulse, including the center. We use the Sagnac transmission, $\tau_x(t)=R-Te^{i\phi_x(t)}$, with the signal phase
\begin{equation}
\phi_\mu(t)=\pi\exp\!\left(-\frac{t^{2}}{2\sigma^{2}}\right),
\qquad
W_{\mathrm{elec}}=2\sqrt{2\ln 2}\,\sigma,
\end{equation}
where $W_{\mathrm{elec}}$ is the full width at half maximum (FWHM) of the phase profile. The decoy phase is zero, $\phi_\nu(t)=0$. The decoy transmission is therefore the constant $R-T$, while the signal transmission changes in both magnitude and phase across the optical pulse. We characterize the drive by the width ratio $R_{\mathrm{pw}}=W_{\mathrm{elec}}/W_{\mathrm{opt}}$.

\begin{figure}[h]
\centering
\includegraphics[width=0.5\columnwidth]{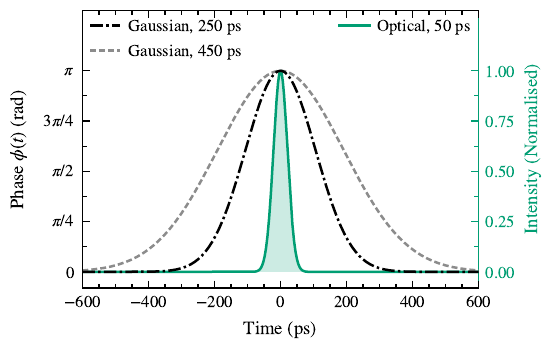}
\caption{Ideal Gaussian signal phase profiles with electrical FWHMs of $250$~ps (black) and $450$~ps (gray), corresponding to $R_{\mathrm{pw}}=5$ and $9$. The green curve shows the $50$-ps Gaussian input optical intensity, normalized to its peak and read against the right axis.}
\label{fig:gaussian-phase-profiles}
\end{figure}

In Fig.~\ref{fig:gaussian-phase-profiles}, we see that increasing the electrical pulse width makes the applied phase more constant over the duration of the optical pulse. Because both Gaussian phase profiles vary across the center of the optical pulse, the complex signal transmission varies in time where the optical intensity is largest. The signal and decoy therefore occupy different temporal modes, since the decoy experiences a constant transmission.

\begin{figure}[h]
\centering
\begin{minipage}[t]{0.48\linewidth}
  \centering
  \includegraphics[width=\linewidth]{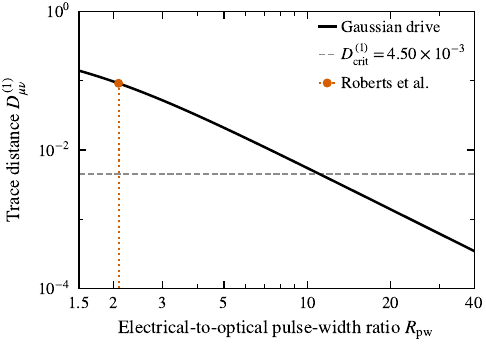}\\[2pt]
  (a)
\end{minipage}\hfill
\begin{minipage}[t]{0.48\linewidth}
  \centering
  \includegraphics[width=\linewidth]{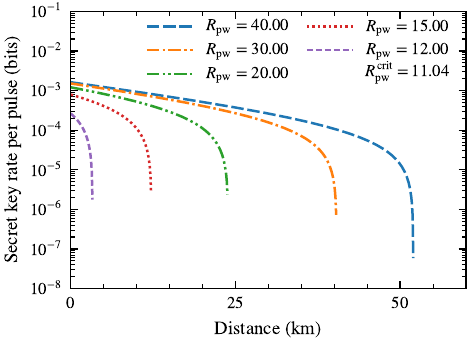}\\[2pt]
  (b)
\end{minipage}
\caption{Ideal Gaussian drives with a $75{:}25$ coupler.
(a)~Single-photon trace distance $D^{(1)}_{\mu\nu}$ versus $R_{\mathrm{pw}}$. The orange marker gives the Gaussian-model prediction, $D^{(1)}_{\mu\nu}=9.15\times10^{-2}$, at the electrical-to-optical pulse-width ratio reported by Roberts et al.~\cite{Roberts2018}, $R_{\rm pw}=125/60\simeq2.08$. The dashed line marks the critical trace distance for a positive key-rate lower bound at zero fiber length for the parameters in (b), $D^{(1)}_{\rm crit}\simeq4.50\times10^{-3}$.
(b)~Asymptotic secret-key-rate lower bounds per emitted signal pulse versus fiber length at the indicated pulse-width ratios, for a $50$-ps optical intensity FWHM, fixed mean photon numbers $\mu=0.48$ and $\nu=0.12$, a vacuum decoy and the Gobby--Yuan--Shields (GYS) channel parameters of the rectangular-drive benchmark. No positive key-rate lower bound is obtained at the critical ratio $R_{\rm pw}^{\rm crit}=11.04$. Only positive bounds are shown.}
\label{fig:gaussian-trace-vs-width}
\label{fig:gaussian-key-rates}
\end{figure}

\begin{table}[h]
\caption{Single-photon trace distance $D_{\mu\nu}^{(1)}$, secret-key-rate lower bound at zero fiber length $R_{\mathrm{key}}^{\mathrm{L}}(0)$, and maximum fiber length $L_{\max}$ with a positive bound, for the ideal Gaussian drives in Fig.~\ref{fig:gaussian-key-rates}. The last row gives the critical width ratio, below which the bound is zero at all fiber lengths.}
\label{tab:gaussian-key-rates}
\centering
\begin{minipage}{0.70\columnwidth}
\begin{ruledtabular}
\begin{tabular}{cccc}
$R_{\mathrm{pw}}$ & $D^{(1)}_{\mu\nu}$ & $R_{\mathrm{key}}^{\mathrm{L}}(0)$ (bit/pulse) & $L_{\max}$ (km) \\
\hline
40 & $3.5\times10^{-4}$ & $1.62\times10^{-3}$ & 52.0 \\
30 & $6.2\times10^{-4}$ & $1.51\times10^{-3}$ & 40.4 \\
20 & $1.4\times10^{-3}$ & $1.21\times10^{-3}$ & 23.9 \\
15 & $2.5\times10^{-3}$ & $7.91\times10^{-4}$ & 12.3 \\
12 & $3.8\times10^{-3}$ & $2.63\times10^{-4}$ & 3.3 \\
11.04 & $4.5\times10^{-3}$ & 0 & 0 \\
\end{tabular}
\end{ruledtabular}
\end{minipage}
\end{table}

Figure~\ref{fig:gaussian-trace-vs-width}(a) shows the resulting single-photon trace distance as $R_{\text{pw}}$ is increased. Unsurprisingly, broader Gaussian drives reduce distinguishability, but at a much slower rate than that of the ideal rectangular drive featured in the main text. For the rectangular drive, widening the electrical pulse moves its edges farther into the optical tails, so the mismatch falls quickly. A Gaussian drive, however, remains curved across the central portion of the optical pulse. Hence, reaching $D_{\mu\nu}^{(1)}<10^{-3}$ requires $R_{\mathrm{pw}}\gtrsim24$, corresponding to an electrical FWHM of approximately $1.2$~ns for the $50$-ps optical pulse.

The dashed line in Fig.~\ref{fig:gaussian-trace-vs-width}(a) connects this distinguishability to the key-rate analysis. For the parameters of Fig.~\ref{fig:gaussian-key-rates}(b), the zero-distance key-rate lower bound vanishes at $D_{\mu\nu}^{(1)}\simeq4.5\times10^{-3}$, corresponding to $R_{\mathrm{pw}}\simeq11.04$. Consequently, neither of the electrical pulse widths in Fig.~\ref{fig:gaussian-phase-profiles} gives a positive bound, despite being several times larger than the optical width. Similarly, evaluating the Gaussian model at the pulse-width ratio reported by Roberts et al.~\cite{Roberts2018} gives $D_{\mu\nu}^{(1)}=9.15\times10^{-2}$, well above this threshold.

In Fig.~\ref{fig:gaussian-key-rates}(b), we see that increasing $R_{\mathrm{pw}}$ improves both the secret-key-rate lower bound and the maximum fiber length for which it remains positive. Table~\ref{tab:gaussian-key-rates} quantifies these improvements. For example, increasing $R_{\mathrm{pw}}$ from $20$ to $40$ raises the zero-distance bound from $1.21\times10^{-3}$ to $1.62\times10^{-3}$ bits per pulse, an increase of approximately $34\%$. Over the same interval, the maximum fiber length increases from $23.9$ to $52.0$~km. 


These results show that signal--decoy distinguishability depends on both the electrical-to-optical pulse-width ratio and the drive waveform. At a given width ratio, an ideal rectangular drive applies a constant phase shift near the center of the optical pulse, so temporal-mode
mismatch arises mainly from the optical tails outside the modulation window. A Gaussian drive, however, produces a phase shift that varies even near the pulse center, where the optical intensity is highest. 
As a result, distinguishability decreases more slowly as the Gaussian drive is widened. Achieving the same single-photon trace distance therefore requires a wider electrical pulse for a Gaussian drive than for an ideal rectangular drive.

\section{Mach--Zehnder Interferometer Intensity Modulation}
\label{sec:mzi}
We now consider a balanced push--pull Mach--Zehnder interferometer (MZI) to examine whether the temporal side-channel identified in the main text persists when the modulator's average optical phase is constant. In this configuration, opposite phase changes in the two arms cancel in the average phase, while their difference controls the output amplitude. This provides a complementary example to the Sagnac modulator: signal and decoy pulses can occupy different temporal modes through amplitude modulation alone.

\subsection{\texorpdfstring{MZI intensity modulation model}{MZI intensity modulation model}}
Figure~\ref{fig:mzi-setup} illustrates a single-ended push--pull geometry. A voltage applied to the central signal electrode produces oppositely directed transverse electric fields in the two gaps. We assume equal electro-optic responses in the two arms, equal optical losses, and balanced input and output couplers. Under these assumptions, the induced arm phase changes have equal magnitudes and opposite signs.
\begin{figure}[h]
 \centering
 \includegraphics[width=0.69\linewidth]{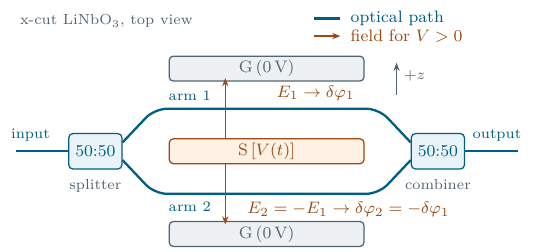}
 \caption{Single-ended push--pull Mach--Zehnder intensity modulator (top view). The signal electrode (S) carries the applied voltage $V_x(t)$ and the outer electrodes (G) are grounded. Arrows show the transverse electric fields for positive drive. }
 \label{fig:mzi-setup}
\end{figure}

A lossless 50:50 coupler can be represented by
\begin{equation}
C=\frac{1}{\sqrt{2}}\begin{pmatrix} 1 & i \\ i & 1 \end{pmatrix},
\label{eq:coupler}
\end{equation}
where $i$ represents a fixed $\pi/2$ coupling phase. With light entering one input port, the output fields are
\begin{equation}
\begin{pmatrix} E_{1} \\ E_{2} \end{pmatrix}
= C\begin{pmatrix} e^{i\phi_{1}} & 0 \\ 0 & e^{i\phi_{2}} \end{pmatrix} C\begin{pmatrix} E_{\rm in} \\ 0 \end{pmatrix}
= \frac{E_{\rm in}}{2}\begin{pmatrix} e^{i\phi_{1}}-e^{i\phi_{2}} \\ i\left(e^{i\phi_{1}}+e^{i\phi_{2}}\right) \end{pmatrix}.
\label{eq:mzi-fields}
\end{equation}
Define the phase difference and average phase as
\begin{equation}
\Delta\phi(t)=\phi_{1}(t)-\phi_{2}(t),\qquad \bar{\phi}(t)=\frac{1}{2}\left[\phi_{1}(t)+\phi_{2}(t)\right].
\label{eq:mzi-phases}
\end{equation}
In terms of these phases,
\begin{align}
E_{1} = iE_{\rm in}e^{i\bar{\phi}}\sin\frac{\Delta\phi}{2}, \qquad E_{2} = iE_{\rm in}e^{i\bar{\phi}}\cos\frac{\Delta\phi}{2}.
\label{eq:mzi-outputs}
\end{align}
The corresponding power transmissions are
\begin{equation}
T_{1}=\sin^{2}\frac{\Delta\phi}{2},\qquad T_{2}=\cos^{2}\frac{\Delta\phi}{2}.
\label{eq:mzi-transmissions}
\end{equation}

For an arm phase difference of $\Delta \phi =0$, the first output port is dark ($T_{1}=0$) and the second is bright ($T_{2}=1$). That is reversed for an arm phase difference of $\Delta \phi =\pi$. We can choose to use output port 1 and define $\Delta \phi =0$ at its transmission minimum.

Next, we relate voltage to phase. For identical modulators with a linear phase response, write
\begin{equation}
\phi_{j}(t)=\phi_{j,0}+\frac{\pi}{V_{\pi,\rm arm}}V_{j}(t),\qquad j=1,2,
\label{eq:arm-phase}
\end{equation}
where $\phi_{j,0}$ is the static arm phase at the reference bias and $V_{\pi,\rm arm}$ is the effective arm-voltage change that produces a $\pi$ phase shift. Consequently,
\begin{equation}
\Delta\phi(t)=\Delta\phi_{0}+\frac{\pi}{V_{\pi,\rm arm}}\left[V_{1}(t)-V_{2}(t)\right],
\label{eq:phase-difference-voltage}
\end{equation}
where $\Delta\phi_{0}=\phi_{1,0}-\phi_{2,0}$. This linear voltage-to-phase relation is a model for the phase shifter, while the two-field interference equation above is the MZI itself.

For balanced push--pull operation, we define the differential drive voltage $v(t)$ by
\begin{equation}
V_{1}(t)=+\frac{v(t)}{2},\qquad V_{2}(t)=-\frac{v(t)}{2}.
\label{eq:push-pull}
\end{equation}
The two phase changes are opposite, so their average remains constant. With the static bias adjusted to the dark point, $\Delta\phi_{0}=0$ and
\begin{equation}
\Delta\phi(t)=\frac{\pi\,v(t)}{V_{\pi,\rm arm}},\qquad \tau(t)=ie^{i\bar{\phi}_{0}}\sin\!\left[\frac{\pi\,v(t)}{2V_{\pi,\rm arm}}\right].
\label{eq:mzi-tau}
\end{equation}
For the first port that is dark at rest, both the signal and decoy states are driven.

Table~\ref{tab:mzi-settings} gives the constant-drive settings for a signal-to-decoy transmission ratio of $4:1$. These values apply exactly to ideal rectangular drives with the same electrical pulse width and timing. As shown in Fig.~\ref{fig:mzi-voltage-profiles}(a), for such ideal rectangular drives, the transmission at output port 1 is constant within the electrical pulse and zero outside it for both settings. The normalized signal and decoy modes are therefore identical, giving $D^{(1)}_{\mu\nu}=0$ at every $R_{\rm pw}$. Thus, ideal rectangular driving produces no temporal-mode leakage in the MZI intensity modulator,as shown in Fig.~\ref{fig:mzi-trace-keyrate}(a).
\begin{table}[h]
\caption{Push--pull settings of the MZI intensity modulator at output port 1, from Eqs.~\eqref{eq:mzi-transmissions} and \eqref{eq:push-pull}. The arm columns give the phase change applied to each arm. The decoy phase $\pi/3$ gives $T_1=1/4$ for a constant drive.}
\label{tab:mzi-settings}
\centering
\begin{minipage}{0.55\columnwidth}
\begin{ruledtabular}
\begin{tabular}{ccccc}
Setting & $T$ & $\Delta\phi$ & Arm 1 & Arm 2 \\
\hline
Signal & $T_{1}=1$ & $\pi$ & $+\pi/2$ & $-\pi/2$ \\
Decoy & $T_{1}=1/4$ & $\pi/3$ & $+\pi/6$ & $-\pi/6$ \\
Vacuum & $0$ & $0$ & $0$ & $0$ \\
\end{tabular}
\end{ruledtabular}
\end{minipage}
\end{table}

\subsection{Finite modulation bandwidth}
All plots in this subsection use a Gaussian input optical intensity with a $50$-ps FWHM. The MZI operates in balanced push--pull mode with output port 1 biased at its transmission minimum, and the signal and decoy pulse energies are calibrated to maintain $\nu/\mu=1/4$. The electrical-response model uses the filter bandwidths, Butterworth order, and numerical time step listed in Table~\ref{tab:supp-params}. Figure~\ref{fig:mzi-voltage-profiles}~(a) shows ideal rectangular drives, while panel~(b) includes the bandwidth limitations of the modulation chain. Both panels use nominal electrical pulse widths of $250$ and $450$~ps, corresponding to $R_{\rm pw}=W_{\rm elec}/W_{\rm opt}=5$ and $9$, with the electrical and optical pulse midpoints aligned. Figure~\ref{fig:mzi-trace-keyrate}~(a) sweeps this nominal width ratio and compares the bandwidth-limited MZI with a $75{:}25$ Sagnac modulator under ideal and bandwidth-limited rectangular driving. Figure~\ref{fig:mzi-trace-keyrate}~(b) evaluates the MZI key-rate bounds at the indicated width ratios using asymptotic weak-plus-vacuum decoy-state BB84, fixed emitted mean photon numbers $\mu=0.48$ and $\nu=0.12$, and the same GYS channel parameters as in the main text.
\begin{figure}[h]
\centering
\begin{minipage}[t]{0.49\linewidth}
\raggedright\textbf{(a)}\\
\includegraphics[width=\linewidth]{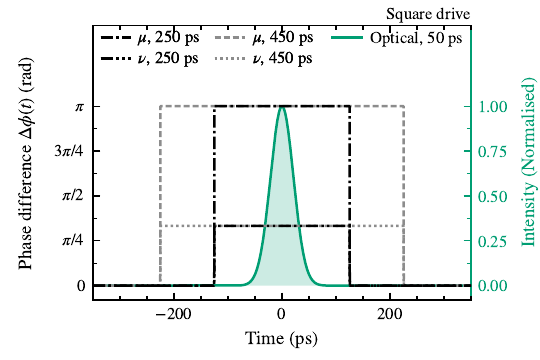}
\end{minipage}\hfill
\begin{minipage}[t]{0.49\linewidth}
\raggedright\textbf{(b)}\\
\includegraphics[width=\linewidth]{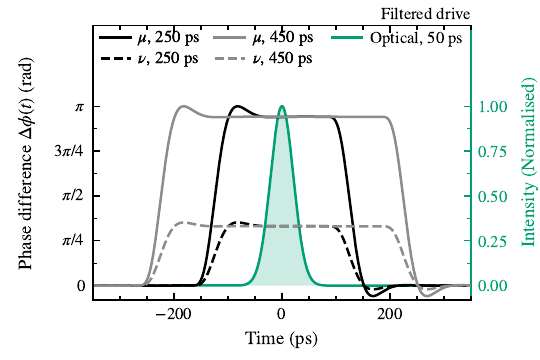}
\end{minipage}
\caption{Arm phase difference $\Delta\phi(t)$ of the push--pull MZI for (a) ideal rectangular drives and (b) bandwidth-limited drives, at nominal electrical pulse widths of $250$~ps (black) and $450$~ps (gray). Solid and dashed curves denote the signal and decoy settings, respectively, with ideal constant-drive phase levels of $\pi$ and $\pi/3$. Panel~(b) uses the filter parameters in Table~\ref{tab:supp-params}. The green curve shows the Gaussian input optical intensity with a $50$-ps FWHM (right axis; peak-normalized).}
\label{fig:mzi-voltage-profiles}
\end{figure}

\begin{figure}[h]
\centering
\begin{minipage}[t]{0.49\linewidth}
\raggedright\textbf{(a)}\\
\includegraphics[width=\linewidth]{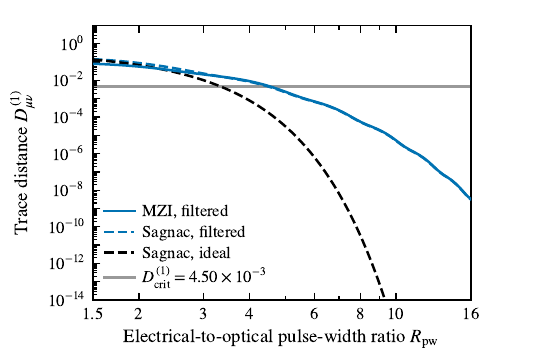}
\end{minipage}\hfill
\begin{minipage}[t]{0.49\linewidth}
\raggedright\textbf{(b)}\\
\includegraphics[width=\linewidth]{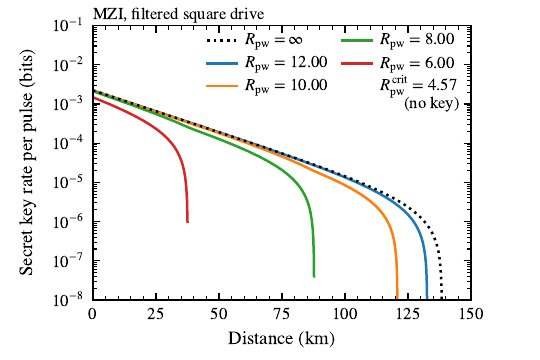}
\end{minipage}
\caption{(a) Single-photon signal--decoy trace distance $D^{(1)}_{\mu\nu}$ versus the nominal electrical-to-optical pulse-width ratio $R_{\rm pw}$ for the bandwidth-limited MZI (solid blue), compared with the Sagnac modulator under bandwidth-limited (dashed blue) and ideal rectangular (dashed black) driving. The dash-dotted line marks the approximate zero-distance cutoff of the key-rate lower bound, $D^{(1)}_{\rm crit}\simeq4.50\times10^{-3}$. (b) Secret-key-rate lower bounds versus fiber length for the bandwidth-limited MZI at the indicated $R_{\rm pw}$. No positive key-rate lower bound is obtained at the critical ratio $R_{\rm pw}^{\rm crit}=4.57$. The dotted curve represents an infinitely wide electrical pulse; only positive bounds are shown. The optical pulse and filter model are those of Fig.~\ref{fig:mzi-voltage-profiles}(b).}
\label{fig:mzi-trace-keyrate}
\end{figure}

Figure~\ref{fig:mzi-trace-keyrate} (b) shows that widening the electrical pulse improves the MZI secret-key-rate lower bound and extends the distance over which a positive rate can be certified. This follows the same qualitative behavior as the bandwidth-limited Sagnac results in the main text: moving the electrical transitions farther from the optical pulse reduces the temporal-mode mismatch, allowing the key-rate curves to approach the limit of an infinitely wide electrical pulse. The MZI cutoff occurs near $R_{\rm pw}=4.57$, compared with the Sagnac cutoff near $R_{\rm pw}=4.52$ with bandwidth-limited driving and $R_{\rm pw}=3.35$ with ideal rectangular driving (Tables~\ref{tab:bandwidth} and~\ref{tab:ideal}~ of the main text). 
Although the MZI maintains a constant average optical phase, finite-bandwidth distortion produces different normalized signal and decoy amplitude profiles, which remain sufficient to reduce the certified key rate. As in the Sagnac case, the electrical pulse width must therefore be chosen according to the required transmission distance, rather than solely according to the condition for a positive bound at zero distance.

\section{Key-Rate Calculation}
\label{sec:keyrate}
We consider asymptotic weak-plus-vacuum BB84 with phase-randomized pulses, ideal encoding and no additional setting-dependent leakage. Temporal modes are independent of the encoded bit and basis, and pulses are prepared independently. The channel and numerical parameters are listed in Table~\ref{tab:supp-gys}.
\begin{table}[h]
\caption{Key-rate simulation parameters. Channel parameters follow the GYS experiment~\cite{GYS2004}, as tabulated in Ref.~\cite{Ma2005}. The emitted intensity ratio follows from the ideal transmissions of the $75{:}25$ coupler of Ref.~\cite{Roberts2018}.}
\label{tab:supp-gys}
\centering
\begin{minipage}{0.70\columnwidth}
\begin{ruledtabular}
\begin{tabular}{l c l c}
Parameter & \multicolumn{1}{c}{Value} & Description & Reference \\
\hline
$\alpha$ (dB/km) & 0.21 & Fiber attenuation & \cite{GYS2004,Ma2005} \\
$\eta_{\mathrm{Bob}}$ & 0.045 & Receiver efficiency & \cite{GYS2004,Ma2005} \\
$Y_0$ & $1.7\times10^{-6}$ & Background yield & \cite{GYS2004,Ma2005} \\
$e_d$ & 0.033 & Misalignment error & \cite{GYS2004,Ma2005} \\
$e_0$ & 0.5 & Background error & \cite{Ma2005} \\
$q$ & 0.5 & Sifting factor & \cite{Ma2005} \\
$f$ & 1.22 & Error-correction inefficiency & \cite{Ma2005} \\
$\nu/\mu$ & 0.25 & Emitted intensity ratio & \cite{Roberts2018}
\end{tabular}
\end{ruledtabular}
\end{minipage}
\end{table}

The expected gains and error rates use the low-background channel approximation of Ref.~\cite{Ma2005}:
\begin{align}
\eta(L)&=\eta_{\mathrm{Bob}}10^{-\alpha L/10},
\label{eq:supp-eta}\\
Q_x&\simeq Y_0+1-e^{-\eta(L)x},
\label{eq:supp-gain}\\
E_x Q_x&\simeq e_0Y_0+e_d\bigl(1-e^{-\eta(L)x}\bigr),
\label{eq:supp-qber}
\end{align}
for $x\in\{\mu,\nu\}$, with $Q_0=Y_0$. The temporal-mode distances are obtained from the intensity-modulator models in Secs.~\ref{sec:sagnac}--\ref{sec:mzi}, using a $50$-ps optical FWHM and the filter parameters in Table~\ref{tab:supp-params}.

\subsection{\texorpdfstring{Difference from the leaky-source framework}{Difference from the leaky-source framework}}
\label{sec:tcl}
We use the trace-distance bound of the leaky-source framework of Tamaki et al.~\cite{Tamaki2016}, but the side-channel we identify differs from the leakage considered there in both its physical origin and its model. That framework bounds the differences in yields and error yields between intensity settings by the trace distance between the corresponding states available to Eve. Although Ref.~\cite{Tamaki2016} notes that the analysis applies to any passive leakage, and its general formalism allows the $n$-photon state itself to depend on the intensity setting [their Eq.~(10)], its worked examples concern Trojan-horse attacks (THAs), in which Eve injects light into Alice's device and the setting is carried by the back-reflected light.

In these THA examples, the leakage occupies a separate optical mode. The signal and the back-reflected light then form a product state, $|n\rangle\langle n|\otimes\rho_j$ [their Eq.~(D.1)], and because the signal factor is identical for every setting, the trace distance is independent of $n$. The temporal side-channel has no separate leaked mode and requires no light injected by Eve: the intensity modulator imprints the setting on the temporal mode of the signal photons themselves, so the leakage is carried by every emitted signal photon rather than by additional light. Its trace distance, $D^{(n)}_{\mu\nu}=\sqrt{1-|\gamma_{\mu\nu}|^{2n}}$ [Eq.~\eqref{eq:photon-number-distance}], therefore grows with $n$ and is set by the modulation shape and bandwidth rather than by a leaked intensity. In their Case~1, the leaked light is a coherent state of mean photon number $I_{\max}$ for every setting, carrying the setting in its phase $\theta_j$ [their Eqs.~(28) and (30)], which gives [their Eq.~(D.2)]
\begin{equation}
D_{j,k}=\sqrt{1-\exp\!\left[-4I_{\max}\sin^{2}\!\left(\frac{\theta_k-\theta_j}{2}\right)\right]} .
\label{eq:tcl-case1}
\end{equation}

Although the two leakages are physically distinct, Eq.~\eqref{eq:tcl-case1} still lets us express the temporal side-channel as an equivalent THA leakage intensity, which sets the scale of the two side-channels against each other. Both trace distances bound the same single-photon yield difference, and for small mode mismatch $D^{(n)}_{\mu\nu}\simeq\sqrt{n}\,D^{(1)}_{\mu\nu}$, so the multiphoton terms, suppressed by $\nu^{n}/n!$, add only a small correction. Setting $\theta_k-\theta_j=\pi$, the worst case for Alice, and inverting Eq.~\eqref{eq:tcl-case1} gives $I_{\rm eq}=-\tfrac14\ln\bigl[1-(D^{(1)}_{\mu\nu})^2\bigr]$. Reference~\cite{Tamaki2016} finds that below $I_{\max}\approx10^{-12}$ photons per pulse the key rate approaches the no-leakage case over short and medium distances [their Case~2, Fig.~3]; this corresponds to $D^{(1)}_{\mu\nu}\approx2\times10^{-6}$, consistent with the small reduction we find at $D^{(1)}_{\mu\nu}\sim10^{-6}$ (Fig.~\ref{fig:keyrate-vs-D1} of the main text). By contrast, our critical value $D^{(1)}_{\mu\nu}\simeq4.5\times10^{-3}$ corresponds to $I_{\rm eq}\approx5\times10^{-6}$, and the operating point of Ref.~\cite{Roberts2018} ($D^{(1)}_{\mu\nu}=5.94\times10^{-2}$ for the ideal drive) corresponds to $I_{\rm eq}\approx9\times10^{-4}$ photons per pulse, nine orders of magnitude above the level found to be harmless. This mapping sets a scale rather than an exact equivalence: Ref.~\cite{Tamaki2016} optimizes the key rate over the leakage phases and Alice's intensities with its own channel parameters, whereas we fix $\mu$ and $\nu$ and use the GYS parameters.

\subsection{Vacuum-yield lower bound}
Starting from the two decoy gains,
\begin{align}
& \nu e^{\nu_{1}}Q_{\nu_{1}}-\nu_{1}e^{\nu}Q_{\nu} \notag \\
& = \nu \sum^{\infty}_{n=0} \frac{\nu_{1}^{n}}{n!}Y^{\nu_{1}}_{n}-\nu_{1}\sum^{\infty}_{n=0} \frac{\nu^{n}}{n!}Y^{\nu}_{n} \notag \\
& = (\nu-\nu_{1})Y_{0}+\sum^{\infty}_{n=1} \frac{1}{n!}\left(\nu\nu_{1}^{n}Y_{n}^{\nu_{1}}-\nu_{1}\nu^{n}Y^{\nu}_{n}\right) \notag \\
& = (\nu-\nu_{1})Y_{0}+\sum^{\infty}_{n=1} \frac{\nu\nu_{1}}{n!}\left(\nu_{1}^{n-1}Y_{n}^{\nu_{1}}-\nu^{n-1}Y^{\nu}_{n}\right) \notag \\
& \leq (\nu-\nu_{1})Y_{0}+\sum^{\infty}_{n=1} \frac{\nu\nu_{1}}{n!}\nu_{1}^{n-1}\left(Y^{\mu}_{n}+2D^{(n)}_{\mu\nu_{1}}\right)-\sum^{\infty}_{n=1} \frac{\nu\nu_{1}}{n!}\nu^{n-1}\left(Y^{\mu}_{n}-2D_{\mu\nu}^{(n)}\right) \notag \\
& = (\nu-\nu_{1})Y_{0}+\sum^{\infty}_{n=1} \frac{\nu\nu_{1}^{n}}{n!}\left(2D^{(n)}_{\mu\nu_{1}}\right)+\sum^{\infty}_{n=1} \frac{\nu^{n}\nu_{1}}{n!}\left(2D^{(n)}_{\mu\nu}\right)+\nu\nu_{1}\sum^{\infty}_{n=1} \frac{1}{n!}Y^{\mu}_{n}\left(\nu_{1}^{n-1}-\nu^{n-1}\right) \notag \\
& \leq (\nu-\nu_{1})Y_{0}+2\nu\nu_{1}\left(\sum^{\infty}_{n=1}\frac{\nu_{1}^{n-1}}{n!}D^{(n)}_{\mu\nu_{1}}+\sum^{\infty}_{n=1}\frac{\nu^{n-1}}{n!}D^{(n)}_{\mu\nu}\right) \notag \\
& = (\nu-\nu_{1})Y_{0}+\mathcal{L}_{0}(\mu,\nu,\nu_{1}),
\end{align}
where the last step drops a nonpositive term, since $Y_{n}^{\mu}\geq0$ and $\nu_{1}^{n-1}\leq\nu^{n-1}$ for every $n\geq1$, and where the leakage penalty $\mathcal{L}_{0}(\mu,\nu,\nu_{1})$ is
\begin{align}
    \mathcal{L}_{0} (\mu,\nu,\nu_{1})\equiv 2\nu \nu_{1}\left( \sum^{\infty}_{n=1}\frac{\nu_{1}^{n-1}}{n!}D^{(n)}_{\mu \nu_{1}}+\sum^{\infty}_{n=1}\frac{\nu^{n-1} }{n!}D^{(n)}_{\mu \nu} \right).
\end{align}
Rearranging for $Y_{0}$,
\begin{align}
    (\nu -\nu_{1})Y_{0} \geq \nu e^{ \nu_{1} }Q_{\nu_{1}}-\nu_{1}e^{ \nu }Q_{\nu}-\mathcal{L}_{0} (\mu,\nu,\nu_{1}).
\end{align}
Hence,
\begin{align}
    Y_{0}\geq Y_{0}^{L}=\max \left\{ \frac{1}{\nu -\nu_{1}}\Big[ \nu e^{ \nu_{1} }Q_{\nu_{1}}-\nu_{1}e^{ \nu }Q_{\nu}-\mathcal{L}_{0} (\mu,\nu,\nu_{1}) \Big] , 0 \right\},
\end{align}
where the superscript $L$ denotes a proven lower bound.

\subsection{Single-photon yield lower bound}
Subtracting the two decoy gains and using $Y_{0}^{\nu}=Y_{0}^{\nu_{1}}=Y_{0}$ gives
\begin{align}
& e^{\nu}Q_{\nu}-e^{\nu_{1}}Q_{\nu_{1}} \notag \\
& = \sum^{\infty}_{n=0}\frac{\nu^{n}}{n!}Y^{\nu}_{n}-\sum^{\infty}_{n=0}\frac{\nu_{1}^{n}}{n!}Y^{\nu_{1}}_{n} \notag \\
& = Y_{0}^{\nu}-Y_{0}^{\nu_{1}}+\nu Y_{1}^{\nu}-\nu_{1}Y_{1}^{\nu_{1}}+\sum^{\infty}_{n=2}\frac{1}{n!}\left(\nu^{n}Y^{\nu}_{n}-\nu_{1}^{n}Y^{\nu_{1}}_{n}\right) \notag \\
& \leq \nu\left(Y^{\mu}_{1}+2D^{(1)}_{\mu\nu}\right)-\nu_{1}\left(Y^{\mu}_{1}-2D^{(1)}_{\mu\nu_{1}}\right)+\sum^{\infty}_{n=2}\frac{1}{n!}\left[\nu^{n}\left(Y^{\mu}_{n}+2D^{(n)}_{\mu\nu}\right)-\nu_{1}^{n}\left(Y^{\mu}_{n}-2D^{(n)}_{\mu\nu_{1}}\right)\right] \notag \\
& = (\nu-\nu_{1})Y_{1}^{\mu}+2\nu D^{(1)}_{\mu\nu}+2\nu_{1}D^{(1)}_{\mu\nu_{1}}+\sum^{\infty}_{n=2}\frac{1}{n!}\left[(\nu^{n}-\nu_{1}^{n})Y^{\mu}_{n}+2\nu^{n}D^{(n)}_{\mu\nu}+2\nu_{1}^{n}D^{(n)}_{\mu\nu_{1}}\right] \notag \\
& = (\nu-\nu_{1})Y_{1}^{\mu}+2\sum^{\infty}_{n=1}\frac{\nu^{n}}{n!}D^{(n)}_{\mu\nu}+2\sum^{\infty}_{n=1}\frac{\nu_{1}^{n}}{n!}D^{(n)}_{\mu\nu_{1}}+\sum^{\infty}_{n=2}\frac{\nu^{n}-\nu_{1}^{n}}{n!}Y^{\mu}_{n} \notag \\
& \leq (\nu-\nu_{1})Y_{1}^{\mu}+2\sum^{\infty}_{n=1}\frac{\nu^{n}}{n!}D^{(n)}_{\mu\nu}+2\sum^{\infty}_{n=1}\frac{\nu_{1}^{n}}{n!}D^{(n)}_{\mu\nu_{1}}+\frac{\nu^{2}-\nu_{1}^{2}}{\mu^{2}}\left(e^{\mu}Q_{\mu}-Y_{0}^{L}-\mu Y_{1}^{\mu}\right) \notag \\
& = \left(\nu-\nu_{1}-\frac{\nu^{2}-\nu_{1}^{2}}{\mu}\right)Y_{1}^{\mu}+2\sum^{\infty}_{n=1}\frac{\nu^{n}}{n!}D^{(n)}_{\mu\nu}+2\sum^{\infty}_{n=1}\frac{\nu_{1}^{n}}{n!}D^{(n)}_{\mu\nu_{1}}+\frac{\nu^{2}-\nu_{1}^{2}}{\mu^{2}}\left(e^{\mu}Q_{\mu}-Y_{0}^{L}\right).
\end{align}
The second inequality bounds the $n\geq2$ terms using $\mu>\nu+\nu_{1}$~\cite{Ma2005}. As for the vacuum yield, we define the leakage penalty for the single-photon yield lower bound as
\begin{align}
    \mathcal{L}_{1}(\mu,\nu,\nu_{1}) \equiv 2\sum^{\infty}_{n=1} \frac{\nu^{n}}{n!} D^{(n)}_{\mu \nu}+2\sum^{\infty}_{n=1} \frac{\nu_{1}^{n}}{n!} D^{(n)}_{\mu \nu_{1}} .
\end{align}
Solving for $Y_{1}^{\mu}$ yields
\begin{align}
Y_{1}^{\mu}\geq Y_{1}^{\mu,L} = \max\Bigg\{0,\ \frac{\mu}{\mu(\nu-\nu_{1})-(\nu^{2}-\nu_{1}^{2})}\Bigg[ & e^{\nu}Q_{\nu}-e^{\nu_{1}}Q_{\nu_{1}}-\frac{\nu^{2}-\nu_{1}^{2}}{\mu^{2}}\left(e^{\mu}Q_{\mu}-Y_{0}^{L}\right) \notag \\
& -\mathcal{L}_{1}(\mu,\nu,\nu_{1})\Bigg]\Bigg\}.
\end{align}

\subsection{Single-photon phase-error upper bound}
The $n$-dependent upper bound is
\begin{align}
e_{1}^{\mu}\leq e_{1}^{\mu,U} = \min\left\{K^{\mu},K^{\nu},K^{\nu_{1}},K^{\mu\nu},K^{\mu\nu_{1}}\right\}.
\end{align}
The five bounds are
\begin{align}
K^{\mu} & = \frac{e^{\mu}Q_{\mu}E_{\mu}-e_{0}Y_{0}^{L}}{\mu Y_{1}^{\mu,L}} \\
K^{\nu} & = \frac{e^{\nu}Q_{\nu}E_{\nu}-e_{0}Y_{0}^{L}+2\nu D^{(1)}_{\mu\nu}}{\nu Y_{1}^{\mu,L}} \\
K^{\nu_{1}} & = \frac{e^{\nu_{1}}Q_{\nu_{1}}E_{\nu_{1}}-e_{0}Y_{0}^{L}+2\nu_{1}D^{(1)}_{\mu\nu_{1}}}{\nu_{1}Y_{1}^{\mu,L}} \\
K^{\mu\nu} & = \frac{e^{\mu}Q_{\mu}E_{\mu}-e^{\nu}Q_{\nu}E_{\nu}+2\sum^{\infty}_{n=1}\frac{\nu^{n}}{n!}D^{(n)}_{\mu\nu}}{(\mu-\nu)Y_{1}^{\mu,L}} \\
K^{\mu\nu_{1}} & = \frac{e^{\mu}Q_{\mu}E_{\mu}-e^{\nu_{1}}Q_{\nu_{1}}E_{\nu_{1}}+2\sum^{\infty}_{n=1}\frac{\nu_{1}^{n}}{n!}D^{(n)}_{\mu\nu_{1}}}{(\mu-\nu_{1})Y_{1}^{\mu,L}}
\end{align}
For the weak-plus-vacuum protocol, the terms involving division by $\nu_{1}=0$ are omitted, and $K^{\mu \nu_{1}}=K^{\mu}$. Hence,
\begin{align}
    e^{ \mu,U }_{1} = \min \left\{ K^{\mu}, K^{\nu}, K^{\mu \nu} \right\}.
\end{align}
Because $D^{(n)}_{\mu\nu}$ varies with $n$, we retain the photon-number dependence in the Poisson-weighted corrections, summing through $n_{\max}=15$ and bounding the remaining tail (Sec.~\ref{sec:truncation}).

\subsection{\texorpdfstring{Truncation of the photon-number sums}{Truncation of the photon-number sums}}
\label{sec:truncation}
The leakage penalties $\mathcal{L}_{0}$ and $\mathcal{L}_{1}$ and the bounds $K^{\mu\nu}$ and $K^{\mu\nu_{1}}$ contain infinite Poisson-weighted sums of $D^{(n)}_{\mu\omega}$ with $\omega\in\{\nu,\nu_{1}\}$. Since $\mathcal{L}_{0}=2\nu\sum_{n\geq1}\nu_{1}^{n}D^{(n)}_{\mu\nu_{1}}/n!+2\nu_{1}\sum_{n\geq1}\nu^{n}D^{(n)}_{\mu\nu}/n!$, every such sum has the form $\sum_{n\geq1}\omega^{n}D^{(n)}_{\mu\omega}/n!$. Because $D^{(n)}_{\mu\omega}$ depends on $n$, these sums have no closed form and must be truncated. For a cutoff $N$, we split
\begin{equation}
\sum_{n=1}^{\infty}\frac{\omega^{n}}{n!}D^{(n)}_{\mu\omega}=\sum_{n=1}^{N}\frac{\omega^{n}}{n!}D^{(n)}_{\mu\omega}+\sum_{n=N+1}^{\infty}\frac{\omega^{n}}{n!}D^{(n)}_{\mu\omega}.
\label{eq:supp-truncation-split}
\end{equation}
Since $0\leq D^{(n)}_{\mu\omega}\leq1$ and every term is nonnegative, the remainder is bounded by the Poisson tail $\sum_{n=N+1}^{\infty}a_{n}$, where $a_{n}\equiv\omega^{n}/n!$. For $n\geq N+1$, the ratio of consecutive terms satisfies $a_{n+1}/a_{n}=\omega/(n+1)\leq\omega/(N+2)\equiv r$, and $r<1$ whenever $\omega<N+2$. Bounding the tail by a geometric series then gives
\begin{equation}
0\leq\sum_{n=N+1}^{\infty}\frac{\omega^{n}}{n!}D^{(n)}_{\mu\omega}\leq\frac{\omega^{N+1}}{(N+1)!}\,\frac{1}{1-\omega/(N+2)}.
\label{eq:supp-truncation-bound}
\end{equation}
For the weak decoy $\nu=0.12$ and $N=n_{\max}=15$, the right-hand side is $8.9\times10^{-29}$, many orders of magnitude below the leakage penalties relevant here; for example, $2\nu D^{(1)}_{\mu\nu}=2.4\times10^{-7}$ at $D^{(1)}_{\mu\nu}=10^{-6}$. Adding the bound of Eq.~\eqref{eq:supp-truncation-bound} to the truncated sum keeps every penalty an upper bound, so the truncation does not affect the certified key rates.

\fi
\end{document}